\documentclass[11pt]{article}
\usepackage[a4paper,margin=1in]{geometry}
\usepackage[numbers,square]{natbib}
\PassOptionsToPackage{hyphens}{url}
\usepackage{hyperref}
\usepackage{amsmath,amssymb,amsthm}
\usepackage{tabularx}
\usepackage{booktabs}

\theoremstyle{plain}
\newtheorem{theorem}{Theorem}
\newtheorem{lemma}[theorem]{Lemma}
\newtheorem{corollary}[theorem]{Corollary}

\theoremstyle{definition}

\makeatletter
\def\@endtheorem{\endtrivlist}
\makeatother

\newcounter{rrule}
\newenvironment{rrule}{\refstepcounter{rrule}\par\smallskip\noindent
\textbf{Rule \arabic{rrule}.}\quad}{}

\newcommand{\G}{\mathcal{G}}
\newcommand{\HH}{\mathcal{H}}
\newcommand{\PP}{\mathcal{P}}
\newcommand{\Z}{\mathcal{Z}}

\begin{document}
\title{Subexponential parameterized algorithms for graph modification problems}
\author{Dekel Tsur\thanks{Stein Faculty of Computer and Information Science,
Ben-Gurion University of the Negev, Israel.
Email: \href{mailto:dekelts@cs.bgu.ac.il}{dekelts@cs.bgu.ac.il}.}}
\date{}
\maketitle

\begin{abstract}
OpenAI and Anthropic recently refuted the Exponential Time Hypothesis with
independently developed subexponential-time algorithms for \textsc{3-SAT}.
For every fixed nonempty finite family of graphs $\HH$, we use their exact
counting results to give a randomized $2^{o(k)} n^{O(1)}$-time algorithm
for vertex deletion to $\HH$-free forests.
The problem asks whether one can delete at most $k$ vertices from an
$n$-vertex graph to obtain a forest with no induced copy of any member of $\HH$.
Using a Boolean tensor contraction bound, we also give deterministic algorithms
for \textsc{Co-Path Packing} and \textsc{Co-Path Set} that run in time
subexponential in $k$.
These problems ask whether a graph can be turned into a linear
forest by deleting at most $k$ vertices or at most $k$ edges, respectively.
\end{abstract}

\section{Introduction}

In a graph modification problem, the input is a graph $G$ and a nonnegative
integer $k$, and the goal is to decide whether at most $k$ allowed operations
can transform $G$ into a member of a fixed graph class $\G$.
A central question for these problems is how the running time depends on $k$.
We call an algorithm subexponential in $k$ if it runs in $2^{o(k)} n^{O(1)}$
time, where $n = |V(G)|$.
Under the Exponential Time Hypothesis (ETH), \citet{komusiewicz2018tight}
ruled out deterministic algorithms with this running time for vertex deletion
to any nontrivial hereditary graph class.
For the problem of eliminating all induced copies of a fixed graph $H$,
\citet{aravind2017dichotomy} proved the same conditional lower bound for edge
deletion when $H$ has at least two edges and for edge editing when $H$ has at
least three vertices.

OpenAI and Anthropic independently refuted ETH by solving \textsc{3-SAT} in
time subexponential in the number of variables
\citep{openai2026eth,claude2026eth}.
This raises the question of which graph modification problems admit algorithms
whose running time is subexponential in $k$.
\citet{bhattacharjee2026weighted} gave such an algorithm for \textsc{Vertex Cover}.
\citet{firbas2026cluster} and \citet{kundu2026aftereth} independently gave
such algorithms for \textsc{Cluster Editing}, parameterized by the edit distance
to a cluster graph.
Kundu et al. also obtained a running time subexponential in $k$ for
vertex deletion to any graph class characterized by a fixed finite family
of forbidden induced subgraphs.
They also gave a randomized subexponential algorithm for \textsc{Feedback Vertex Set}.

For a fixed nonempty finite family $\HH$ of graphs, we first consider vertex
deletion to the class of $\HH$-free forests.
A graph is \emph{$\HH$-free} if it contains no induced copy of any member of $\HH$.
Combining our reduction to \textsc{Feedback Vertex Set} with the randomized
algorithm of \citet{kundu2026aftereth}, we obtain a subexponential algorithm
for vertex deletion to $\HH$-free forests.
We also consider two deletion problems whose target graphs are linear forests.
\textsc{Co-Path Packing} asks whether one can delete at most $k$ vertices from $G$
to obtain a linear forest (a graph in which every connected component is a path).
\textsc{Co-Path Set} asks whether one can delete at most $k$ edges from $G$
to obtain a linear forest.
We give deterministic algorithms for both problems that run in $2^{o(k)} n^{O(1)}$ time.
They use the Boolean tensor contraction bound of
\citet[Theorem~D.1]{openai2026eth}, stated as Hypothesis~1 by
\citet{wu2026counting}.

\section{Vertex deletion to forests with forbidden induced subgraphs}

In \textsc{Feedback Vertex Set with Hitting Constraints},
the input is an undirected graph $G$, a nonnegative integer $k$,
and a family $\Z$ of subsets of $V(G)$.
We ask whether $\Z$ has a hitting set $S \subseteq V(G)$ of size at most $k$
such that $G-S$ is acyclic.

\begin{lemma}\label{lem:reduction}
Given an instance $(G,k,\Z)$ of
\textup{\textsc{Feedback Vertex Set with Hitting Constraints}} in which every
member of $\Z$ is nonempty, one can construct an equivalent instance $(G',k')$
of \textup{\textsc{Feedback Vertex Set}} in polynomial time.
The instance satisfies $|V(G')| \leq |V(G)| + O(d^2 |\Z|)$ and
$k \leq k' \leq k + d|\Z|$, where $d$ is the maximum size of a member of $\Z$
(or zero if $\Z$ is empty).
\end{lemma}
\begin{proof}
We first create a multigraph $G'_0$ from $G$ as follows.
For each $X \in \Z$, add a private vertex $x_{X,v}$ for each $v \in X$ and
join it to $v$ by two parallel edges.
For each unordered pair $\{u,v\} \subseteq X$, add two parallel edges
between $x_{X,u}$ and $x_{X,v}$.
Let $k' = k + \sum_{X \in \Z} (|X|-1)$.

Suppose $S$ is a solution to $(G,k,\Z)$ and start with $S'=S$.
For each $X \in \Z$, choose $v \in X \cap S$ and add to $S'$ all the private
vertices for $X$ except $x_{X,v}$.
Then $|S'| \leq k'$.
The graph $G'_0-S'$ consists of the forest $G-S$ and one isolated private
vertex for each member of $\Z$, so $S'$ is a feedback vertex set of $G'_0$.

Conversely, let $S'$ be a feedback vertex set of $G'_0$ of size at most $k'$.
For each $X \in \Z$, at most one private vertex for $X$ survives, since any
two such vertices form a cycle of length two.
If all private vertices for $X$ are in $S'$, choose any $v \in X$, remove
$x_{X,v}$ from $S'$, and add $v$ to $S'$.
This exchange preserves acyclicity because the restored vertex is isolated,
and it does not increase $|S'|$.
After these exchanges, each $X$ has one surviving private vertex $x_{X,v}$.
Its neighbor $v$ must belong to $S'$, since the two edges between them
would otherwise form a cycle.
Thus $S' \cap V(G)$ meets every member of $\Z$ and leaves a forest in $G$.
Its size is at most $k' - \sum_{X \in \Z} (|X|-1) = k$.

Finally, obtain the simple graph $G'$ by subdividing one edge of each
parallel pair in $G'_0$.
A feedback vertex set of $G'_0$ remains one in $G'$.
Conversely, if a feedback vertex set $S$ of $G'$ contains a subdivision vertex,
replace it by either endpoint of the subdivided edge.
The restored vertex has degree at most one, so this preserves acyclicity.
After these replacements, $S$ is a feedback vertex set of $G'_0$, since any
cycle in $G'_0-S$ would yield a cycle in $G'-S$ after subdivision.

Each $X$ contributes $O(|X|^2)$ vertices to $G'$, and the formula for $k'$
gives the stated budget bounds.
\end{proof}

\begin{theorem}\label{thm:Hfree}
Let $\HH$ be a fixed nonempty finite family of graphs and $\G$ the class of
$\HH$-free forests.
Set $d = \max\bigl(\{2\} \cup \{|V(H)| : H \in \HH\}\bigr)$.
Suppose that there is a deterministic or Monte Carlo algorithm for
\textup{\textsc{Feedback Vertex Set}} with running time
$2^{O(k/f(k))} n^{O(1)}$, where $f$ is nondecreasing and tends to infinity.
Assume also that $0 < f(k) \leq k$ for $k \geq 1$ and that $f(k)$ can be
computed in $k^{O(1)}$ time.
Then vertex deletion to $\G$ admits an algorithm of the same type with
running time $2^{O_d(k/f(k)^{1/(4d-3)})} n^{O_d(1)} = 2^{o(k)} n^{O_d(1)}$.
\end{theorem}
\begin{proof}
For bounded $k$, we can test all sets of at most $k$ vertices in polynomial
time, so assume that $k$ is sufficiently large.
Let $a = 4d-4$.

Let $(G,k)$ be an input instance.
Define $\Z$ to be the family of vertex sets $X$ such that $G[X]$ is isomorphic to
a graph in $\HH$.
We can enumerate $\Z$ in $n^{O_d(1)}$ time by testing all sets of at most $d$
vertices.
If $\Z$ contains the empty set, reject.
Otherwise, if $k \geq n$, accept by deleting all vertices.
For every $S \subseteq V(G)$, an induced copy survives in $G-S$ precisely
when its vertex set is disjoint from $S$.
Thus $(G,k)$ is equivalent to the instance $(G,k,\Z)$ of
\textsc{Feedback Vertex Set with Hitting Constraints}.
Let $\delta = 2^{-j}$ for an integer $j \geq 2$ to be chosen below.
The sparsification algorithm of \citet[Theorem~6.1]{kundu2026aftereth}
runs in $2^{\delta k}(n+j)^{O_d(1)}$ time and produces families
$\Z_1,\ldots,\Z_p$ of subsets of $V(G)$ with the following properties.
\begin{enumerate}
\item\label{enu:1}
$p \leq 2^{\delta k}$.

\item\label{enu:2}
Every set in every output family has at most $d$ elements.

\item\label{enu:3}
In each family $\Z_i$, every vertex of $G$ belongs to at most
$t = O_d(\delta^{-a})$ sets.

\item\label{enu:4}
Every hitting set of $\Z$ of size at most $k$ hits every member of at least
one family $\Z_i$.

\item\label{enu:5}
Every hitting set of any family $\Z_i$ also hits $\Z$.

\end{enumerate}

Discard each family that contains the empty set or has more than $kt$ members.
By property~\ref{enu:3}, $k$ vertices can hit at most $kt$ members of a family.
By properties~\ref{enu:4} and~\ref{enu:5}, a feedback vertex set of size at
most $k$ hits $\Z$ if and only if it hits at least one retained family.
If no family remains, reject.
For each retained family $\Z_i$, apply Lemma~\ref{lem:reduction} to
$(G,k,\Z_i)$ to obtain an instance $(G_i,k_i)$ of \textsc{Feedback Vertex Set}.
Run the assumed algorithm on these instances and accept if any call accepts.
For a Monte Carlo algorithm with error probability at most $1/3$, use
independent repetitions and a majority vote to reduce the error probability
on each instance to at most $1/(3p)$.
This takes $O(\log(p+1))$ repetitions per call, and the union bound gives
an overall error probability of at most $1/3$.
If the algorithm has no false positives, a single run per instance suffices,
since on a yes-instance at least one call has success probability at least $2/3$.

We now analyze the running time of the algorithm.
Let $K = k+dkt$.
For every retained family, $|\Z_i| \leq kt$, so Lemma~\ref{lem:reduction} gives
$k \leq k_i \leq K = O_d(k \delta^{-a})$.
By property~\ref{enu:2}, $|\Z_i| = O_d(n^d)$, hence $|V(G_i)| = n^{O_d(1)}$.
Since $f$ is nondecreasing,
$k_i/f(k_i) \leq K/f(k) = O_d(k \delta^{-a}/f(k))$.
When amplification is needed, we run the \textsc{Feedback Vertex Set} algorithm
independently $O(\log(p+1))$ times on each reduced instance $(G_i,k_i)$.
Since $p \leq 2^{\delta k}$ and $k < n$, these runs increase the time per
instance by a factor of at most $O(1+\delta k) = O(n)$.
Therefore, the total running time of the algorithm is
\[ 2^{\delta k} \left(2^{O_d(k \delta^{-a}/f(k))} n^{O_d(1)} + (n+j)^{O_d(1)} \right)
= 2^{O_d(k(\delta + \delta^{-a}/f(k)))} (n+j)^{O_d(1)}. \]

Let $r = f(k)^{1/(a+1)}$ and $j = \lceil \log r \rceil$.
Since we assumed that $k$ is large and $f(k)$ tends to infinity,
we have $j \geq 2$.
By definition, $\delta = 2^{-j}$ satisfies
$1/(2r) < \delta \leq 1/r$.
The upper bound gives $k \delta \leq k/r$ and the lower bound gives
\[ \frac{k \delta^{-a}}{f(k)}
\leq \frac{k \cdot(2r)^a}{f(k)}
= \frac{2^a k}{r} = O_d(k/r),
\]
where the first equality uses $r^{a+1} = f(k)$.
Since $f(k) \leq k$, $j = O(\log k)$.
It follows that the running time of the algorithm is
$2^{O_d(k/f(k)^{1/(4d-3)})} n^{O_d(1)}$.
\end{proof}

Applying Theorem~\ref{thm:Hfree} to the \textsc{Feedback Vertex Set}
algorithm of \citet[Theorem~1.6]{kundu2026aftereth} gives the following corollary.

\begin{corollary}
Let $\HH$ be a fixed nonempty finite family of graphs.
Under the Counting $d$-SAT Assumption of \citet{kundu2026aftereth}, vertex
deletion to the class of $\HH$-free forests admits a subexponential Monte Carlo
algorithm with no false positives.
\end{corollary}

Let $S_i$ be the tree obtained from the claw $K_{1,3}$ by subdividing each
edge $i$ times.
For $i=0,1,2$, the $\{S_i\}$-free forests are precisely the linear forests,
caterpillar forests, and lobster forests, respectively.
The vertex deletion problems for linear forests and caterpillar forests are
known as \textsc{Co-Path Packing} and \textsc{Pathwidth-One Vertex Deletion},
respectively.

\section{Co-Path Packing}

\begin{theorem}
\textup{\textsc{Co-Path Packing}} can be solved deterministically in
$2^{o(k)} n^{O(1)}$ time.
\end{theorem}
\begin{proof}
We describe a branching algorithm for \textsc{Co-Path Packing}.
Fix an integer $D \geq 3$ for the entire recursion, chosen below as a function
of the input budget.
At each instance $(G,k)$, return `no' if $k < 0$.
If $k \geq |V(G)|$, return `yes', since we can delete all vertices.
Otherwise, apply the first applicable rule in the list below.

\begin{rrule}\label{rule:degree}
If $v$ has degree $d > D$, recurse on $(G - \{v\},k-1)$.
If $k < d-2$, return the answer to this call.
Otherwise, for each unordered pair $\{x,y\} \subseteq N(v)$, also recurse on
$(G-(N(v) \setminus \{x,y\}),k-(d-2))$.
Return `yes' if and only if at least one branch returns `yes'.
\end{rrule}

\begin{rrule}\label{rule:path}
If $C$ is a connected component of $G$ that is a path, then recurse on $(G-C,k)$.
\end{rrule}

\begin{rrule}\label{rule:cycle}
If $C$ is a connected component of $G$ that is a chordless cycle, then
recurse on $(G-C,k-1)$.
\end{rrule}

\begin{rrule}\label{rule:sigma}
Let $\sigma(G) = \sum_{v \in V(G)} \max\{0, \deg_G(v)-2\}$.
If $\sigma(G) > 2Dk$, return `no'.
\end{rrule}

\begin{rrule}\label{rule:path2}
If there are three distinct vertices $v_1,v_2,v_3$ of degree two such that
$v_1 v_2, v_2 v_3 \in E(G)$, delete $v_2$ and add the edge $v_1 v_3$ to obtain $G'$.
Recurse on $(G',k)$.
\end{rrule}

If no rule applies to $(G,k)$, solve the instance as follows.
Let $A_{s,c}(G)$ be the number of sets $S \subseteq V(G)$ of size $s$
such that $G-S$ is a linear forest with exactly $c$ components.
With a degree cap of two on retained vertices,
\citet[Theorem~8 and the proof of Corollary~9]{wu2026counting} compute all
$A_{s,c}(G)$ for $0 \leq s \leq \min\{k,|V(G)|\}$ and $0 \leq c \leq |V(G)|$
under their Hypothesis~1.
Return `yes' if and only if at least one of these counts is positive.

Rules~\ref{rule:path} and~\ref{rule:cycle} are correct because a path component
requires no deletions and a cycle component requires exactly one.
Rule~\ref{rule:degree} is branching rule~(B1) of \citet{liu2026copath}, and
Rule~\ref{rule:path2} is their reduction rule~$\ast 3$ (Lemma~14).

When Rule~\ref{rule:sigma} is reached, the maximum degree is at most $D$.
Deleting a vertex removes its contribution of at most $D-2$ to $\sigma$ and
decreases the contribution of each of its at most $D$ neighbors by at most one.
Thus $k$ deletions can decrease $\sigma$ by at most $2Dk$.
Every linear forest $H$ has $\sigma(H) = 0$, so the rule correctly rejects the instance.

We now analyze the running time of the algorithm.
Only Rule~\ref{rule:degree} branches.
At a vertex of degree $d > D$, it makes one call of cost one and, if the remaining
budget is at least $d-2$, $\binom{d}{2}$ additional calls of cost $d-2$.
For a sufficiently large absolute constant $c$, let $a_t = (c \log t)/t$
for $t \geq 3$ and set $a = a_D$.
Since $(\log t)/t$ decreases for $t \geq 3$, we have $a \geq a_d$ and hence
\begin{equation}\label{eq:branching}
2^{-a} + \binom{d}{2} 2^{-(d-2)a}
\leq 2^{-a_d} + \binom{d}{2} 2^{-(d-2)a_d} \leq 1.
\end{equation}
For fixed $c > 3$, the last inequality holds for all sufficiently large $d$,
since $\binom{d}{2} 2^{-(d-2)a_d} = O(d^{2-c})$ while
$1-2^{-a_d} = \Theta((\log d)/d)$.
Increasing $c$ handles the finitely many remaining values of $d$.

With $D$ fixed, let $L(k)$ be the maximum number of leaves generated from an
instance with parameter $k$.
We prove $L(k) \leq 2^{ak}$ by induction on $k$.
A tree with no branching node has one leaf, which satisfies the bound for
every $k \geq 0$.
In particular, $L(0) = 1$, since whenever Rule~\ref{rule:degree} applies
with $k = 0$, it makes exactly one recursive call.
If the tree has a branching node, let $k' \leq k$ be the parameter at the
topmost such node, and let $d$ be the degree of the vertex chosen there.
At least one branch of cost $d-2$ is taken, so $k' \geq d-2$.
By the induction hypothesis and inequality~\eqref{eq:branching},
the number of leaves is at most
\[
L(k'-1) + \binom{d}{2} L(k'-(d-2))
\leq 2^{ak'} \left(2^{-a} + \binom{d}{2} 2^{-(d-2)a}\right)
\leq 2^{ak'} \leq 2^{ak}.
\]

Fix an input instance $(G,k)$ and consider a leaf $(G',k')$ of its recursion
tree that reaches the counting step.
By Rules~\ref{rule:path} and~\ref{rule:cycle}, $G'$ has no path or cycle components.
The vertices of degree~2 in $G'$ induce a disjoint union of paths.
Let $\PP$ be the set of these path components, and let
$B = \{v \in V(G') : \deg_{G'}(v) \geq 3\}$.
By Rule~\ref{rule:path2}, each path in $\PP$ has at most two vertices.
Each such path has two edges to vertices outside it.
At least one of these edges meets $B$, since otherwise the path and its two
degree-one neighbors would form a path component of $G'$.
It follows that
\[ |\PP| \leq \sum_{v \in B} \deg_{G'}(v) \leq 3 \sigma(G') \leq 6Dk' \leq 6Dk. \]
The second inequality uses $x \leq 3(x-2)$ for $x \geq 3$, and the third
follows from Rule~\ref{rule:sigma}.
Every edge with neither endpoint in $B$ lies in a path of $\PP$ or joins such
a path to a degree-one vertex.
Each path contains at most one edge and has at most one edge to a degree-one
vertex, so
\[ |E(G')| \leq \sum_{v \in B} \deg_{G'}(v) + 2 |\PP| = O(Dk). \]
Since $G'$ has no isolated vertices, $|V(G')| \leq 2|E(G')| = O(Dk)$.

At a counting leaf with $N = |V(G')|$, the algorithm takes
$2^{O(N (\log \log N)^2 / \sqrt{\log N})}$ time
\citep[Eq.~(33)]{wu2026counting}.
For bounded $k$, we can enumerate all sets $S \subseteq V(G)$ of size at most
$k$ in polynomial time and accept if $G-S$ is a linear forest for some $S$.
For sufficiently large $k$, set
\[ D = \left\lceil \frac{(\log k)^{1/4}}{\sqrt{\log \log k}} \right\rceil \geq 3. \]
Summing the counting time over at most $2^{ak}$ leaves gives
\begin{align*}
2^{ak} \cdot 2^{O(Dk (\log \log (Dk))^2 / \sqrt{\log (Dk)})}
&= 2^{O((k \log D)/D + Dk (\log \log k)^2 / \sqrt{\log k})} \\
&= 2^{O(k (\log \log k)^{3/2} / (\log k)^{1/4})}.
\end{align*}
Each recursive call removes at least one vertex, so the tree has at most
$(n+1) 2^{ak}$ nodes.
The work at each node apart from counting is polynomial in $n$, giving a
total running time of $2^{o(k)} n^{O(1)}$.
\end{proof}

\section{Co-Path Set}

\begin{theorem}
\textup{\textsc{Co-Path Set}} can be solved deterministically in
$2^{o(k)} n^{O(1)}$ time.
\end{theorem}
\begin{proof}
Given an instance $(G,k)$ of \textsc{Co-Path Set}, apply the kernelization algorithm
of \citet[Theorem~2]{li2015smaller}.
It either rejects the instance or returns an equivalent instance $(G',k')$
with $k' \leq k$ and $|V(G')| \leq 4k'$.
If $|E(G')| > |V(G')|+k$, reject the instance, since deleting at most $k'$
edges leaves more than $|V(G')|$ edges and hence leaves a cycle.
We can therefore assume that $|E(G')| \leq |V(G')|+k \leq 5k$.

For a graph $H$, let $L(H)$ denote its line graph.
The vertices of $L(H)$ are the edges of $H$, and two distinct vertices of
$L(H)$ are adjacent if and only if the corresponding edges share an endpoint.
A graph $H$ is a linear forest if and only if $L(H)$ is acyclic
\citep[Proposition~5]{chartrand1971forbidden}.
Identifying each edge of $H$ with its vertex in $L(H)$, we have
$L(H-S) = L(H)-S$ for every $S \subseteq E(H)$.
It follows that the instance $(G',k')$ is equivalent to the \textsc{Feedback Vertex Set}
instance $(L(G'),k')$.
Since $|V(L(G'))| = |E(G')| \leq 5k$ and $|E(L(G'))| = O(k^2)$,
\citet[Theorem~1]{wu2026counting} compute the number of feedback vertex sets
of each size in $2^{O(k (\log \log k)^2 / \sqrt{\log k})}$ time under their
Hypothesis~1.
We accept if and only if the count is positive for some size $s \leq k'$.
Including kernelization, the total running time is
$n^{O(1)} + 2^{O(k (\log \log k)^2 / \sqrt{\log k})}$.
\end{proof}

\section*{Declaration of generative AI use}

ChatGPT was used to obtain the results in this paper.
The author simplified some arguments and verified the results.
The author wrote the first draft of the manuscript and subsequently used ChatGPT
to assist with revisions.
The author takes full responsibility for the final manuscript.

\end{document}